\documentclass[
  aps,
  prl, reprint,
  longbibliography,
  floatfix, nofootinbib
]{revtex4-2}

\usepackage{amsmath,amssymb,bm}
\usepackage{graphicx}
\usepackage{array,booktabs,longtable}
\usepackage{xcolor}
\usepackage{hyperref}

\hypersetup{
  colorlinks=true,
  linkcolor=black,
  citecolor=black,
  urlcolor=black
}

\definecolor{ColorAdded}{RGB}{0,0,0}
\definecolor{CLyellow}{RGB}{190,150,0}
\definecolor{CLorange}{RGB}{235,110,0}

\begin{document}

\title{
Inhomogeneous Bulk--Boundary Correspondence via the Spectral Localizer
}

\author{Yan-Qi Wang}
\email{yanqi.wang@gatech.edu}
\affiliation{
School of Physics,
Georgia Institute of Technology,
Atlanta, Georgia 30332, USA
}

\author{Ruiqi Xu}
\altaffiliation[Current affiliation: ]{The Hong Kong University of Science and Technology (HKUST)}
\affiliation{
School of Physics,
Georgia Institute of Technology,
Atlanta, Georgia 30332, USA
}

\author{Arnab Seth}
\altaffiliation[Current affiliation: ]{Korea Advanced Institute of Science and Technology (KAIST)}
\affiliation{
School of Physics,
Georgia Institute of Technology,
Atlanta, Georgia 30332, USA
}

\author{Itamar Kimchi}
\email{ikimchi3@gatech.edu}
\affiliation{
School of Physics,
Georgia Institute of Technology,
Atlanta, Georgia 30332, USA
}
\date{December 1, 2026}

\begin{abstract}
Generalizing bulk--boundary correspondence to inhomogeneous topological systems such as Chern mosaics requires assignment of a local topological invariant.
Such a quantized local Chern number
can be efficiently computed using the \textit{spectral localizer}, which
uses a Clifford algebra to combine the Hamiltonian with spatial position operators weighted by a dimensionful parameter $\kappa$. 
Here we derive bulk--boundary correspondence for the spectral localizer at small $\kappa$.
We find that a domain wall hosts  a  localizer zero mode
through a Jackiw--Rebbi soliton in momentum space along the wall.
Chirality is produced by the Clifford algebra orientation. 
We generalize the soliton to higher even dimensional topological phases and identify a generic contribution by the mixed quantum metric.

\end{abstract}

\maketitle

\emph{Introduction.---}Bulk--boundary correspondence ties the quantized
Hall response of a Chern insulator to the net chirality of its edge
channels
\cite{thouless_quantized_1982,haldane_model_1988,
halperin_quantized_1982,hatsugai_chern_1993,
kellendonk_edge_2002,graf_bulkedge_2013,
hasan_colloquium_2010,qi_topological_2011}.
It is usually formulated for a homogeneous sample with a sharp edge, but many systems of current interest show inhomogeneous topology. For example, scanning probes of Chern insulators \cite{grover_chern_2022}
and rhombohedral graphene \cite{auerbach_isospin_2025} in van der Waals materials show
mosaics of microscopic domains with various Chern numbers and magnetization.
Such inhomogeneous topology with multiple domains goes beyond the case of amorphous systems with a uniform topological invariant
\cite{agarwala_topological_2017,mitchell_amorphous_2018,
fulga_aperiodic_2016}, for which various formulations \cite{loring_disordered_2011,prodan_disordered_2011, prodan_bulk_2016} such as coarse-grained A-B-C-region constructions \cite{kitaev_anyons_2006}, the global Bott index  
\cite{loring_disordered_2011}, and the local marker  \cite{bianco_mapping_2011} are appropriate. In particular, the local marker necessarily averages to zero across an entire sample and thus has large unphysical contributions of opposite sign along boundaries  \cite{bianco_mapping_2011, dornellas_quantized_2022, borhani_realspace_2025, kolar_robustness_2026}.

One promising approach to defining and numerically computing a local quantized topological invariant has recently emerged in Loring's mathematical construction of the \textit{spectral localizer} \cite{loring_theory_2015, loring_finite_2017, loring_guide_2019,loring_spectral_2019,loring_spectral_2020,cerjan_local_2022,cerjan_classifying_2024}.
Its finite matrix methods rely on the Bott index of almost commuting matrices \cite{loring_ktheory_1988,exel_invariants_1991,loring_disordered_2011, hastings_topological_2011} with various extensions
\cite{
loring_almost_2013,
boersema_ktheory_2016,
loring_almost_2016,
loring_computing_2020,
doll_skew_2021,
cerjan_spectral_2023,
wong_probing_2023,
cheng_revealing_2023,
garcia_clifford_2024,
cerjan_classifying_2024,
doll_topological_2025,
rodriguez-vega_dimensional_2025,
stoiber_spectral_2025,
wong_nonlinear_2025,
wong_quantitative_2025,
berkolaiko_loring_2025,
loring_transforming_2026,
wong_efficient_2026,
wong_dynamically_2026}
and applications
\cite{michala_wavepacket_2021,
cerjan_operatorbased_2022,
benalcazar_chiralsymmetric_2022,
dixon_classifying_2023,
cerjan_quadratic_2023,
wong_classifying_2024,
cerjan_local_2024,
cerjan_classifying_2024,
spataru_topological_2025,
lee_classification_2025,
dureth_probing_2025,
zhu_topological_2025,
cerjan_detecting_2025,
cerjan_multivariable_2025}.
For concreteness we now specialize to two spatial dimensions, returning to higher dimensions later.
For a finite two-dimensional system with Hamiltonian $H$ and position
operators $X,Y$, the localizer at probe energy $E$ and probe position
$(x,y)$ is
\begin{equation}
L_\kappa(E,x,y)
=(H-E)\sigma_z
+\kappa\left((X-x)\sigma_x
+(Y-y)\sigma_y \right) ,
\label{eq:L2d}
\end{equation}
where the Pauli matrices $\sigma$ act on an added two-component degree of
freedom, the \emph{Clifford spinor}, which doubles the physical Hilbert space, and $\kappa>0$, with units of
energy per length, relates the scales of position and energy.
Whenever $L_\kappa$ is invertible, the local Chern number
$C_L(E,x,y)=\tfrac12\operatorname{sig}L_\kappa$ is an integer
and is efficient to evaluate, and deep in the bulk it agrees with
the occupied-band Chern number.
Because $C_L$ is an integer,  $C_L(x,y)$ consists of domains separated by boundaries on which one eigenvalue $\lambda_0$ of
$L_\kappa$ crosses zero, changing the signature $\operatorname{sig}L_\kappa$ by 2 and $C_L$ by 1.
Localizer states with vanishing eigenvalues are approximately
localized jointly in energy and position.
Such a zero crossing should correspond to the chiral edge mode at the matching domain wall of the Hamiltonian; making this correspondence precise is the main motivation of this work.

The difficulty is easy to see at $\kappa=0$, where the localizer becomes
$L_0=\operatorname{diag}(+(H-E),\,-(H-E))$.
The Clifford spinor then labels a direct copy of the Hamiltonian $+H$ and
an  inverted copy $-H$ with all energies reversed.
The two copies have opposite Chern numbers (since Chern numbers of occupied and unoccupied bands sum to zero)
and the signature of $L_0$ vanishes identically.
A chiral edge mode $E_{\mathrm{edge}}(k)$ of the Hamiltonian appears twice,
with both signs $\pm[E_{\mathrm{edge}}(k)-E]$, as a physical chiral mode and an unphysical
antichiral copy.
All the topological information in $C_L$ must therefore come from
how the position operators couple the chiral and antichiral edge modes.

This difficulty suggests an approach based on small $\kappa$. 
Indeed, defining $C_L$ through the spectral localizer requires $\kappa$ to be numerically fairly small, with a lower bound set 
by the bulk gap divided by linear system size \cite{loring_spectral_2020,cerjan_classifying_2024,cerjan_detecting_2025}.
Deep in the bulk of a uniform gapped system, a Taylor expansion in $\kappa$ produces the local marker as its leading order term \cite{jezequel_explicit_2026}.
Hamiltonians with a gapless bulk have  also 
been studied \cite{schulz-baldes_invariants_2021,schulz-baldes_spectral_2023,
franca_topological_2024}. 
However, the localizer mode that enables the change of $C_L$ corresponding to the physical chiral edge mode has not yet been determined.

Here we work at small $\kappa$ to relate the localizer zero modes
to the Hamiltonian edge modes,  deriving the origin of chirality in
the bulk--boundary correspondence for the spectral localizer.
Projecting the localizer onto an isolated chiral edge branch with
conserved tangential momentum gives a one-dimensional Dirac operator
in momentum space, in which the edge dispersion measured from $E$
acts as a mass that changes sign at the crossing momentum $k_*$
and the tangential position operator acts as the kinetic term.
In the linearized problem, a momentum-space Jackiw--Rebbi mechanism
\cite{jackiw_solitons_1976} selects a single normalizable zero mode:
normalizability removes one of the two doubled copies and leaves
a Gaussian wavepacket whose Clifford spinor is polarized along
$\mp\sigma_y$ for edge velocity $v\gtrless0$.
We note that similar solitons appear in metallic or semimetallic systems with a gapless bulk 
\cite{schulz-baldes_invariants_2021,schulz-baldes_spectral_2023,franca_topological_2024}.
Since $\sigma_y$ multiplies the normal coordinate in
Eq.~\eqref{eq:L2d}, moving the probe across the edge shifts this mode
linearly through zero with slope $\kappa\operatorname{sgn}(v)$, so
$\Delta C_L=\operatorname{sgn}(v)$ for a probe moving
along $+y$ across an edge along $x$, a local form of bulk--boundary
correspondence.
The overall sign reflects the known choice between the two
orientations of the Clifford generators, producing chirality.
The  localizer excited states lie at $\pm\sqrt{2\kappa|v|}$, so the
spectrum also yields the edge velocity.
To leading order the crossing sits at the mean normal position of the
edge state at $k_*$, not at the geometric interface; at order $\kappa$ it is displaced by the finite
momentum width of the packet and by virtual coupling to states outside
the edge branch.
The latter displacement is proportional to a mixed quantum metric
between boundary momentum and a normal potential gradient
\cite{provost_riemannian_1980}, so two boundaries with the same edge
dispersion can be told apart by where $C_L$ jumps.
We test these predictions against full-lattice localizer calculations
for a Qi--Wu--Zhang (QWZ) interface \cite{qi_topological_2006} and
extend the selection mechanism to boundary Weyl cones in even bulk
dimensions, with an explicit four-dimensional lattice example.

\begin{figure}[t]
    \centering
    \includegraphics[width=\columnwidth]{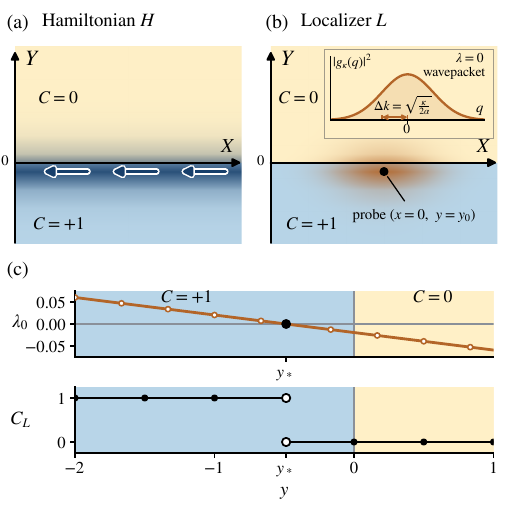}
    \caption{
    Hamiltonian and localizer edge states at a topological domain wall.
    (a) A system with a $C=0$ and $C=1$ Chern insulator interface hosts a chiral edge mode (left-moving for this $Y=0$ edge).
    (b) The localizer hosts a corresponding zero mode at a probe position $y=y_0$ at any $x$, with $x$-momentum wavepacket $g_\kappa(q)$ of width $\Delta k=\sqrt{\kappa/(2\alpha)}$ set as a soliton solution at small $\kappa$.
    (c) Qi--Wu--Zhang (QWZ) model localizer computations  show eigenvalue zero crossing at $y_*\simeq-0.487$ (for $\kappa=0.04$, $E=0$, $96\times64$ open system), in agreement with the leading-order boundary-projected result $y_P=-1/2+\kappa/3$ [Eq.~\eqref{eq:QWZ_projected_crossing}] used for the analytical derivations. The corresponding change in $C_L$ is determined by the localizer zero mode Clifford spinor which encodes its chirality.}
    \label{fig:geometry_mechanism}
\end{figure}

\emph{Notation.---}Consider the interface in Fig.~\ref{fig:geometry_mechanism}(a) with a domain wall (edge) running along $X$ at $Y=0$. For concreteness let us take  a Chern insulator with
$C=+1$ for $Y<0$ and a trivial insulator with $C=0$ for $Y>0$.
We write $X,Y$ for position operators and $x,y$
for the localizer probe position.
Assuming $X$ translation symmetry at the edge we Fourier transform the Hamiltonian to  $H(k)$ with $k=k_x$ the momentum along the edge. 
The Hamiltonian has a low energy edge mode $e^{ikX}u_k(Y)$ described by the normalized state $u_k(Y)$ at
momentum $k$, with dispersion $E_{\mathrm{edge}}(k)$ so that 
$H(k)u_k=E_{\mathrm{edge}}(k)u_k$. Due to the bulk gaps the state is localized at the edge with a finite  mean $y$ position
$\bar y(k)=\langle u_k|Y|u_k\rangle$.
The Hamiltonian edge dispersion crosses the localizer probe energy $E$ at momentum $k_*$,
$E_{\mathrm{edge}}(k_*)=E$, with velocity $v=E_{\mathrm{edge}}'(k_*)$. 
The edge state mean normal position generically has $k$-dependence 
$c=\bar y'(k_*)$ 
(primes denote momentum derivatives).
We will also write expressions to linear order in $q=k-k_*$, giving $E_{\mathrm{edge}}(k_*+q)-E \approx vq$ and
$\bar y(k_*+q) \approx y_0+cq$ with $y_0=\bar y(k_*)$.  

Turning now to the localizer, we denote its eigenvalues by 
  $\lambda$; near a zero crossing we
track the eigenvalue of smallest magnitude, $\lambda_0(y)$, and the
nearest ``excitation'' pair $\lambda_{1,\pm}$ above and below it.
In addition to $y_0$ defined by the Hamiltonian we will discuss two $y$ positions defined via the localizer:
the localizer zero crossing $y_*$ defined by $\lambda_0(y_*)=0$, and
the corresponding crossing $y_P$ of the boundary-projected localizer.

\emph{Boundary-projected localizer.---}
To study the localizer's low energy theory we might be tempted to focus on $k=k_*$ where the Hamiltonian zero mode appears. 
However, this limit is insufficient: 
it leaves the two
Clifford-spinor components degenerate and cannot describe tangential
localization on the gapless edge continuum (Appendix~\ref{app:reduction}).
Instead, we retain a momentum
interval $\mathcal I_{\mathrm{edge}}$. To do so, define the projector $P(k)=|u_k\rangle\langle u_k|$ with complement $Q=1-P$
and similarly, on the Clifford spinor, $\widehat P=P\otimes I_2$.
This allows us to project the localizer to each Hamiltonian edge state by  $\widehat P L_\kappa\widehat P$. Here the  $H$ and $Y$ operators
project to the scalar functions $E_{\mathrm{edge}}(k)$ and $\bar y(k)$.
The $X$ operator acts as $i\partial_k$ (with the parallel-transport gauge 
$\langle u_k|\partial_k u_k\rangle=0$);
a phase transformation
$e^{ixq}(i\partial_k-x)e^{-ixq}=i\partial_k=i\partial_q$
then replaces $X-x$ with just $i\partial_q$.
This gives the boundary-projected localizer, as well as its expansion to linear order in $q$, as
\begin{align}
&L_{\mathrm{edge}}=(E_{\mathrm{edge}}(q)-E)\sigma_z
+\kappa(i\partial_q)\sigma_x
+\kappa(\bar y(q)-y)\sigma_y 
\label{eq:boundary_localizer}
\\
&L_{\mathrm{edge}}^{\mathrm{lin}}(y)
=i\kappa\sigma_x\partial_q
+q(v\sigma_z+\kappa c\sigma_y) -\kappa(y-y_0)\sigma_y .
\label{eq:momentum_JR}
\end{align}
where we have made explicit the probe position $y$ dependence in the linearized expression.
Within the edge projection, the localizer eigenstates $L_{\mathrm{edge}}^{\mathrm{lin}}(y)\boldsymbol f
=\lambda\boldsymbol f$ can then be solved for each probe position $y$ to identify the two-component (Clifford spinor) momentum-space
wavefunctions $\boldsymbol f(q)$. 

\emph{Localizer edge mode soliton.---}
{Equation~\eqref{eq:momentum_JR} can be interpreted as a Jackiw--Rebbi
equation \cite{jackiw_solitons_1976} in momentum space.
Recall that the usual derivation of a topological zero mode at the edge of a topological phase follows from the Jackiw--Rebbi mechanism (and sign-changing mass term) along the real space axis perpendicular to the boundary.
Equation~\eqref{eq:momentum_JR} realizes the same structure with
position and momentum exchanged: $q$ plays the role of position, the
term proportional to $q$ is a mass that changes sign at $q=0$,
and the tangential position operator supplies the kinetic energy term.
The $q$-dependent mass term defines a direction
in the Clifford-spinor space.
To express it using a single Pauli matrix, define
$\xi=(v\sigma_z+\kappa c\sigma_y)/\alpha$ with $\alpha=\sqrt{v^2+\kappa^2c^2}$.
Together with $\eta=\sigma_x$ and
$\zeta=i\eta\xi=(v\sigma_y-\kappa c\sigma_z)/\alpha$,
the ordered triple $(\xi,\eta,\zeta)$ forms a Pauli
basis: each matrix squares to $\mathbf 1$, distinct
matrices anticommute, and $[\xi,\eta]=2i\zeta$.
This rotation acts only on the Clifford spinor
and leaves $q$ unchanged.

The spectrum can be computed most easily by squaring Eq.~\eqref{eq:momentum_JR}.
At $y=y_0$, where Eq.~\eqref{eq:momentum_JR} reads
$i\kappa\eta\partial_q+\alpha q\xi$, squaring gives
\begin{equation}
\bigl[L_{\mathrm{edge}}^{\mathrm{lin}}(y_0)\bigr]^2
=-\kappa^2\partial_q^2+\alpha^2q^2
+\kappa\alpha\zeta .
\label{eq:edge_localizer_squared}
\end{equation}
The first two terms form a harmonic oscillator
with eigenvalues $\kappa\alpha(2n+1)$,
where $n=0,1,\ldots$.
The third term shifts its spectrum.
Writing $s=\pm1$ for the eigenvalue of $\zeta$,
the squared localizer eigenvalues are
$\lambda^2=\kappa\alpha(2n+1+s)$.
The shift cancels the oscillator ground-state
energy only for $n=0$ and $s=-1$.
Thus, for $\kappa>0$  we find that the chiral and antichiral Hamiltonian modes have combined into a single localizer
zero mode at $y=y_0$.
Nonzero $\kappa$ pushes the unphysical modes away from zero nonperturbatively.
At $y_0$ the unsquared operator
anticommutes with $\zeta$, so its nonzero
eigenvalues occur in opposite-sign pairs.
The nearest pair is
\begin{equation}
\lambda_{1,\pm}^{\mathrm{lin}}(y_0)
=\pm\sqrt{2\kappa\alpha}.
\label{eq:momentum_JR_mode_levels}
\end{equation}
The complete eigensystem is
in Appendix~\ref{app:eigensystem}.

The Jackiw--Rebbi mechanism identifies the soliton mode by requiring a  
 normalizable solution, which determines the  soliton's  momentum envelope
and  Clifford spinor.
}
Setting $y=y_0$ and $\lambda=0$, then multiplying
the eigenvalue equation by $\sigma_x$, gives
$\kappa\partial_q\boldsymbol f
=\alpha q\zeta\boldsymbol f$.
The two $\zeta=\pm1$ sectors therefore have
envelopes $\exp[\pm\alpha q^2/(2\kappa)]$.
For $\kappa>0$, normalizability on $q\in\mathbb R$
selects the decaying $\zeta=-1$ sector.
The normalized zero mode is
$\boldsymbol f_0(q)=g_\kappa(q)\chi_-$, with
\begin{equation}
\begin{aligned}
g_\kappa(q)
&=\left(\frac{\alpha}{\pi\kappa}\right)^{1/4}
e^{-\alpha q^2/(2\kappa)},\\
\chi_-
&=\frac{1}{\sqrt{2\alpha}}
\begin{pmatrix}
\sqrt{\alpha+\kappa c}\\
-i\,\operatorname{sgn}(v)\sqrt{\alpha-\kappa c}
\end{pmatrix}.
\end{aligned}
\label{eq:boundary_zero_mode}
\end{equation}
Here $\zeta\chi_-=-\chi_-$,
$\chi_-^\dagger\chi_-=1$, and
$\int\mathrm dq\,|g_\kappa(q)|^2=1$.
The momentum probability has standard deviation
$\Delta q=\Delta k=\sqrt{\kappa/(2\alpha)}$.
In real space the wavepacket is localized  around $X=x$ with standard deviation
$\Delta X=\sqrt{\alpha/(2\kappa)}$, as shown in 
Fig.~\ref{fig:geometry_mechanism}(b).
The $\sigma_y$ polarization
$\chi_-^\dagger\sigma_y\chi_-=-v/\alpha$ of the Clifford spinor
encodes the sign of the edge velocity $v=\partial E_{\rm edge}/\partial k_x$ and hence the mode's chirality.

\emph{Chirality and crossing position.---}
The chirality encoded by the Clifford spinor polarization also determines the spectral flow as the probe moves along $y$.
Let $\lambda_0^{\mathrm{lin}}(y)$ denote the eigenvalue branch
of $L_{\mathrm{edge}}^{\mathrm{lin}}(y)$ that continues from
$\lambda_0^{\mathrm{lin}}(y_0)=0$.
Moving the probe by $\delta y=y-y_0$ adds
$\delta L=-\kappa\delta y\,\sigma_y$, whose expectation value in the zero mode
is $\kappa v\delta y/\alpha$ (Appendix~\ref{app:eigensystem}), giving
\begin{equation}
\lambda_0^{\mathrm{lin}}(y)
=-\kappa\langle\sigma_y\rangle(y-y_0)
=\frac{\kappa v}{\alpha}(y-y_0).
\label{eq:edge_chirality_slope}
\end{equation}
Equation~\eqref{eq:edge_chirality_slope} shows that
right-moving channels cross upward and left-moving channels
cross downward as $y$ increases.
The sign of the chirality is the product of two orientations, that of the
Clifford generators in Eq.~\eqref{eq:L2d} and that of the physical
Hamiltonian, which sets $\operatorname{sgn}(v)$.

A corresponding isolated upward crossing of the full localizer
changes $C_L$ by $+1$, while a downward crossing changes
it by $-1$.
Thus $\Delta C_L=\operatorname{sgn}(v)$  as $y$ increases.
Figure~\ref{fig:geometry_mechanism}(c) illustrates
the downward-crossing case.
The role of the Clifford algebra orientation and an overall sign choice are further discussed in
Appendix~\ref{app:clifford} and Table~\ref{tab:chirality_readout}.

\begin{figure}[t]
    \centering
    \includegraphics[width=\columnwidth]{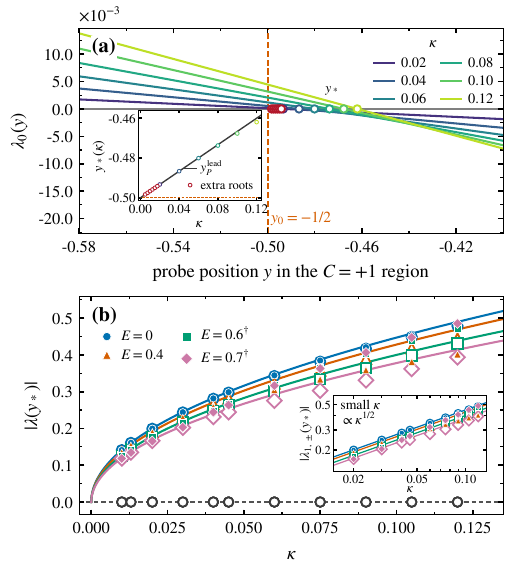}
    \caption{
    Localizer spectra and zero-crossing positions for a QWZ domain wall.
    (a) Zero-mode eigenvalue  $\lambda_0(y)$ at $E=0$ for various $\kappa$. Red circles show $\lambda_0=0$ roots $y_*$ for additional $\kappa$ values $\kappa=0.005+j/400$, $j=0,\ldots,5$, showing convergence to $y_0=-1/2$, as highlighted by the inset comparing to the leading boundary-projected expression $y_P^{\mathrm{lead}}=-1/2+\kappa/3$.
    (b) Localizer eigenvalue magnitudes at zero-crossing $y_*(E,\kappa)$. Black circles show $\lambda_0=0$; colored filled/open  symbols denote positive/negative
    excitation branches respectively. Compare to the solid line prediction
    $\sqrt{2\kappa\alpha}$ at small $\kappa$.
    Inset: same data on log-log plot showing $\kappa^{1/2}$ scaling.
    Daggers on $E=0.6,0.7$ mark them as lying within the bulk spectrum.
    }
    \label{fig:crossing}
\end{figure}

The crossing direction identifies chirality, whereas its
position probes the transverse structure of the edge states and additional features.
The expressions above yielding a zero crossing at $y_0$ correspond to the mean normal position $y_0$ of the $k_*$ Hamiltonian edge state.
For small $\kappa$, the leading projected shift $y_P-y_0$
is $O(\kappa)$: the finite momentum width averages the
curvature of $\bar y(k)$, while dispersion curvature shifts
the mean momentum needed to keep the mean physical energy
at $E$.
The velocity $v$ sets both the momentum width and this
adjustment, and the slope $c$ converts
the adjustment into a normal displacement.
Coupling to states outside the edge branch can produce a further
$O(\kappa)$ shift $y_*-y_P$.
Its leading coefficient is proportional to a mixed component
of the quantum metric \cite{provost_riemannian_1980},
the overlap between the changes of the edge wavefunction
produced by varying the boundary momentum
and by applying a normal potential gradient.
This mixed component,
$g_{kf}=\operatorname{Re}\langle\partial_ku|Q|\partial_fu\rangle$ with
$u(k,f)$ the edge state of $H(k,f)=H(k)+fY$ and $f$ a normal potential
gradient, can have either sign.
The sign of this displacement depends on both this overlap and the
propagation direction.
Thus boundaries with identical edge dispersions can have
different crossing positions through their transverse
wavefunction structure.
Mathematically, $y_*=y_0+\kappa(\beta_{\mathrm{edge}}+\beta_{\mathrm{mix}})+o(\kappa)$
with $\beta_{\mathrm{mix}}=2\operatorname{sgn}(v)g_{kf}$
[Eq.~\eqref{eq:microscopic_crossing_position}], where
$\kappa\beta_{\mathrm{edge}}$ is the leading projected shift $y_P-y_0$.
The derivation and the assumptions involved are given in
End Matter~\ref{app:crossing}.

\emph{Domain wall in QWZ model.---}
We use the mass interface of Fig.~\ref{fig:geometry_mechanism} in the Qi--Wu--Zhang (QWZ) model,
with lattice spacing and hopping energy set to unity.
In each uniform region, the  Bloch Hamiltonian is~\cite{qi_topological_2006}
\begin{equation}
\begin{aligned}
h_{\rm QWZ}(k_x,k_y)
={}&-\sin k_x\,\tau_x+\sin k_y\,\tau_y\\
&+\bigl(m+\cos k_x+\cos k_y\bigr)\tau_z .
\end{aligned}
\label{eq:QWZ_Hamiltonian}
\end{equation}
Here $\tau_i$ act on physical orbitals, and
$m=-1/2$ for $Y<0$ and $m=-3$ for $Y>0$.
The  bulk spectrum has a gap at $(-1/2,1/2)$.
The interface state is given in closed form in
End Matter~\ref{app:crossing} [Eq.~\eqref{eq:QWZ_edge_data}], with
$E_{\mathrm{edge}}(k)=-\sin k$.
At $E=0$, the crossing is $k_*=0$, with
$y_0=-1/2$, $v=-1$, $c=0$, and $\alpha=1$.
The boundary-projected crossing is
\begin{equation}
y_P(\kappa)=-\frac12+\frac13\kappa+O(\kappa^2).
\label{eq:QWZ_projected_crossing}
\end{equation}
The coefficient follows from $\bar y''(0)=4/3$;
see End Matter~\ref{app:crossing}.
Since the transverse state depends on momentum through
$\cos k$, $Q\partial_k u=0$ at this crossing,
and the leading $O(\kappa)$ mixed quantum metric
shift vanishes at $E=0$ though it generically appears at $E\neq 0$.

The results agree with numerical computations of the QWZ model ($C=0,1$ interface as above, 96$\times$64 open system) as shown in 
Figure~\ref{fig:crossing}. 
Excitation branches  (Fig.~\ref{fig:crossing}(b)) are identified by their overlap with  $n=1$ oscillator
states at the smallest $\kappa$, then tracked
by eigenvector overlap.
For $E=0.4$
we have also numerically verified that the difference between $y_*$ and the boundary-projected-localizer result $y_P$, divided by $\kappa$, converges at small $\kappa$ to the mixed quantum metric contribution $2\operatorname{sgn}(v)g_{kf}\simeq-0.619$ (Appendix~\ref{app:numericsyP}).

{\emph{Extension to even dimensions.---}The selection
mechanism is not special to $d=2$.
When the system has even spatial dimension $d=2n$, the localizer uses $d+1$ Clifford
generators, and a minimal boundary theory has a Dirac or Weyl cone with velocity
matrix $V$ in place of the chiral edge branch.
Projecting onto the cone gives one momentum-space Jackiw--Rebbi
operator for each of the $d-1$ tangential directions.
They select a single zero mode, a Gaussian
wavepacket localized in every tangential direction, with first excited
levels $\pm\sqrt{2\kappa\min_j\alpha_j}$, where $\alpha_j$ are the
principal velocities of the cone.
Moving the probe along the normal position axis shifts this mode through zero with a
sign fixed by the chirality of the cone, $\operatorname{sgn}\det V$,
once the orientation of the Clifford generators is chosen; see End Matter~\ref{app:evend}  for details.
}

\emph{Outlook.---}%
We have shown that a jump of the local Chern number at a domain wall is carried by a single localizer state: the edge
wavepacket selected by the momentum-space Jackiw--Rebbi mechanism, producing a characteristic $\sqrt\kappa$ scale of excited levels.
The soliton physics here arises along the domain wall, and in momentum space. This is in contrast to the usual soliton of topological edge modes at the Hamiltonian level which arises along the real space axis perpendicular to the domain wall.
Here, the perpendicular $Y$ axis instead enables an unused Clifford
generator $\sigma_y$, which turns the
zero mode into a signed zero-crossing as the probe moves in $Y$.
This sets the Chern number change $\Delta C_L=\operatorname{sgn}(v)$ across the domain wall.
The single unpaired localizer zero mode carries the physical chirality thanks to the Clifford algebra orientation at nonzero $\kappa$. 
The zero-crossing position generically deviates from the Hamiltonian edge states due to a mixed quantum metric contribution. This could be tested in synthetic
lattices where the localizer spectrum is accessible
\cite{cheng_revealing_2023} and quantum-metric components can be
measured by parameter quenches \cite{tan_quantum_metric_2019} (see End Matter). Finally we note that this physics, and the associated Jackiw--Rebbi soliton, generalizes to domain walls of topological phases in 4D and higher even dimensions.

\emph{Acknowledgments --- }
This work was supported by the U.S. Department of Energy, Office of Science,
Basic Energy Sciences, under Early Career Award Number DE-SC0025478. 

The
authors acknowledge the use of the AI tools ChatGPT (OpenAI; versions 5.6, 6,
and 6.2) and Claude (Anthropic; Fable 5.1 and 5.2) to assist with the
literature search, derivations, and editing. All AI-assisted content was
fully checked by the authors. The authors take full responsibility for the work.

\bibliographystyle{apsrev4-2}

\bibliography{refs}

\clearpage
\appendix
\setcounter{secnumdepth}{3}%

\section*{END MATTER}

\subsection{Crossing position and  mixed quantum metric}
\label{app:crossing}

For $\kappa>0$, the anticommutators
$\{L_\kappa,\sigma_y\}=2\kappa(Y-y)$ and
$\{L_\kappa,\sigma_z\}=2(H-E)$ give the following
identities for a normalized full zero mode:
\begin{equation}
y_*=\langle Y\rangle_{\Phi_0},
\qquad
E=\langle H\rangle_{\Phi_0}.
\label{eq:normal_position_matching}
\end{equation}
A zero mode of the projected localizer similarly satisfies
$y_P=\langle\bar y(k)\rangle$ and
$E=\langle E_{\mathrm{edge}}(k)\rangle$.
For a smooth isolated branch with fixed $v\neq0,c$,
a packet inside its approximately linear momentum window,
and negligible finite-size effects, the narrow packet has
$\langle q^2\rangle=\kappa/(2|v|)+o(\kappa)$.
The projected energy identity gives
$\langle q\rangle
=-\kappa E_{\mathrm{edge}}''/(4v|v|)+o(\kappa)$.
Expanding $\langle\bar y(k)\rangle$  yields
\begin{equation}
\begin{aligned}
y_P-y_0=\kappa\beta_{\mathrm{edge}}+o(\kappa), \ %
\beta_{\mathrm{edge}}
=\frac{\bar y''-(c/v)E_{\mathrm{edge}}''}{4|v|}.
\end{aligned}
\label{eq:qwz_shift_reference}
\end{equation}
Derivatives are evaluated at $k_*$.

For the infinite interface, write $Y=n-1/2$, $n\in\mathbb Z$,
and $k=k_x$.
The positive-$Y$ hopping is
$T=(\tau_z+i\tau_y)/2$.
The interface spinor $\chi_I=(1,1)^T/\sqrt2$ obeys
$\tau_x\chi_I=\chi_I$ and $T^\dagger\chi_I=0$.
Define $r_< =1/2-\cos k$, $r_> =1/(3-\cos k)$,
$A=r_<^2$, and $B=r_>^2$.
For $\cos k>-1/2$, the exact normalized transverse state is
\begin{equation}
\begin{aligned}
&u_k(n)=\mathcal N\chi_I
\begin{cases}
r_<^{-n},n\leq0,\\
r_>^n,n\geq1,
\end{cases}\
\mathcal N^2=\frac{(1-A)(1-B)}{1-AB},
\\
&E_{\mathrm{edge}}(k)=-\sin k, \ 
\bar y(k)=-\frac12+\frac{B}{1-B}-\frac{A}{1-A}.
\end{aligned}
\label{eq:QWZ_edge_data}
\end{equation}
The reference center $y_0=-1/2$ follows directly from
the physical edge profile: at $k_*=0$, $A=B=1/4$ in
Eq.~\eqref{eq:QWZ_edge_data}, so the probability is
symmetric about layer $n=0$, whose coordinate is
$Y=-1/2$.
The coefficient $c$ vanishes when
the mean normal position is even about the crossing,
$\bar y(k_*+q)=\bar y(k_*-q)$.
In the QWZ example, this occurs at $E=0$ and
$k_*=0$, since the transverse profile depends on
momentum through $\cos k$.

For the mass-interface example in
Eq.~\eqref{eq:QWZ_edge_data}, set $w=\cos k$.
Its mean normal position is
\[
\bar y=-\frac12+\frac{1}{(3-w)^2-1}
-\frac{(w-1/2)^2}{1-(w-1/2)^2}.
\]
At $k_*=0$, $\partial_w\bar y=-4/3$ and
$w''(0)=-1$, giving $\bar y''(0)=4/3$.
Also $v=-1$ and $c=E_{\mathrm{edge}}''(0)=0$.
The nearest nonzero eigenvalues of the linearized localizer are
$\lambda_{1,\pm}^{\mathrm{lin}}(y_0)=\pm\sqrt{2\kappa}$.
Thus Eq.~\eqref{eq:qwz_shift_reference} gives
$\beta_{\mathrm{edge}}=1/3$, yielding
Eq.~\eqref{eq:QWZ_projected_crossing}.
The transverse state is even in $k$, so
$Q\partial_k u=0$ at the crossing and its leading
mixed-metric correction vanishes.
Under the assumptions for the full root stated below,
$y_*=-1/2+\kappa/3+o(\kappa)$;
higher-order full-versus-projected differences remain allowed.

In a finite transverse regularization, introduce
$H(k,f)=H(k)+fY$, where $f$ is a normal potential gradient,
and a smooth isolated normalized continuation
$|u(k,f)\rangle$.
The mixed quantum metric \cite{provost_riemannian_1980} is
\[
\begin{aligned}
g_{kf}
&=\operatorname{Re}
\langle\partial_k u|Q|\partial_f u\rangle
\big|_{(k_*,0)}, \ %
Q=I-|u\rangle\langle u|.
\end{aligned}
\]
The full-root expansion additionally assumes that the localizer
restricted to the range of $Q$ is invertible and that the
Schur-complement correction, evaluated on the packet, has a remainder
in the zero-mode eigenvalue, including feedback through
excited states of the edge branch, of $o(\kappa^2)$.
These assumptions are stronger than fixed-momentum
spectral isolation of the physical edge branch.
At $(k_*,0)$, define $D=Q[H(k_*)-E]Q$,
$|a\rangle=Q|\partial_k u\rangle$, and
$|b\rangle=QY|u\rangle$.
In this expansion, the leading inverse on the range of $Q$
is $D^{-1}\sigma_z$.
Since $Q|\partial_f u\rangle=-D^{-1}|b\rangle$,
Pauli multiplication gives the leading Schur-complement correction
$\kappa^2\mathcal C\sigma_z-2\kappa^2g_{kf}I$, where
$\mathcal C=\langle a|D^{-1}|a\rangle
+\langle b|D^{-1}|b\rangle$.
The $\sigma_z$ term is needed at operator level, but its
expectation value in the zero mode contributes only $o(\kappa^2)$,
since $\langle\sigma_z\rangle=\kappa c/\alpha+o(1)$.
The correction to the zero-mode eigenvalue is therefore
$\delta\lambda_{\mathrm{mix}}
=-2\kappa^2g_{kf}+o(\kappa^2)$.
Dividing its negative by the slope
$\kappa\operatorname{sgn}(v)+o(\kappa)$ of the zero-mode branch gives, under these conditions,
\begin{equation}
\begin{aligned}
y_*
&=y_0+\kappa
\bigl(\beta_{\mathrm{edge}}+\beta_{\mathrm{mix}}\bigr)
+o(\kappa),\\
\beta_{\mathrm{mix}}
&=2\,\operatorname{sgn}(v)\,g_{kf}.
\end{aligned}
\label{eq:microscopic_crossing_position}
\end{equation}

The mixed metric offers a possible experimental handle on the crossing
position. We have
\[
y_*-y_P=2\kappa\,\mathrm{sgn}(v)\,g_{kf}+o(\kappa).
\]
In a simulator implementing $H(k,f)=H(k)+fY$ on a common Hilbert
space of transverse layers and physical orbitals, independently
controlled parameters $k$ and $f$ would permit joint parameter
quenches or measurements of transverse-state overlaps to determine
$g_{kf}$, extending established quantum-metric
protocols~\cite{tan_quantum_metric_2019}.
The $f$ derivative must be taken at fixed $k$, without adjusting
momentum to keep the edge energy fixed.
For sudden changes $(\delta k,\pm\delta f)$ from the same smooth,
isolated edge eigenstate at $(k_*,0)$, let $P_\pm$ be the total
probability of occupying states orthogonal to the corresponding
final edge eigenstate.
Then $g_{kf}\simeq(P_+-P_-)/(4\delta k\,\delta f)$ as both increments
are reduced together.
The readout must account for the full transverse state, including
its layer and orbital structure, through state overlaps or total
leakage; orbital pseudospin measurements alone are insufficient.
Together with $y_P$ independently reconstructed from physical edge
dispersion and transverse profiles, this would predict the full
crossing to first order in $\kappa$.
The localizer spectrum has been measured in a
one-dimensional acoustic system~\cite{cheng_revealing_2023},
which suggests a direct spectral test of this prediction.

\subsection{Extension to even dimensions}
\label{app:evend}

The higher-dimensional construction connects topological boundary
cones with the coherent-state picture of matrix geometry, in which a
Dirac-type operator built from matrix coordinates and Clifford
generators defines an emergent geometry through the locus of its zero
modes, and localized zero modes are interpreted as coherent states \cite{debadyn_emergent_2015,karczmarek_noncommutative_2015}.
For a minimal boundary Dirac or Weyl crossing  the localizer selects a Gaussian envelope
in every tangential direction and a unique joint state of the
physical and Clifford spinors. See Appendix \ref{app:4d} for an explicit example in 4D.

In $d=2n$ dimensions, with $p=d-1$ directions tangent
to a  boundary, write $X_a,r_a$ for tangential position operators and probe
coordinates, and $Y,y$ for the normal ones.
Hermitian Clifford generators $\Gamma_\mu$, $\mu=0,\ldots,d$,
act on the Clifford-spinor space $\mathbb C_{\rm loc}^{2^n}$ and obey
$\{\Gamma_\mu,\Gamma_\nu\}=2\delta_{\mu\nu}I$.
The localizer $L_{\kappa}^{(d)}$ is
\begin{equation}
\begin{aligned}
(H-E)\otimes\Gamma_0
+\kappa\sum_{a=1}^{p}(X_a-r_a)\otimes\Gamma_a
+\kappa(Y-y)\otimes\Gamma_d.\nonumber
\end{aligned}
\label{eq:localizer_even_d}
\end{equation}
This is the Dirac-type operator of matrix geometry for matrix
coordinates $(H,\kappa X_1,\ldots,\kappa X_p,\kappa Y)$ and probe
coordinates $(E,\kappa r_1,\ldots,\kappa r_p,\kappa y)$.
For $d=2$, the choice
$(\Gamma_0,\Gamma_1,\Gamma_2)=(\sigma_z,\sigma_x,\sigma_y)$
recovers Eq.~\eqref{eq:L2d}, with $r_1=x$.
After projection onto the boundary cone, the energy--tangential
part has the momentum-space oscillator structure of a linear
Weyl localizer
\cite{schulz-baldes_invariants_2021,schulz-baldes_spectral_2023}.
The operator $I\otimes\Gamma_d$ is the chiral grading of this part.
With the normal term restored, the first-order slope of the
zero-mode eigenvalue in $y$ is set by its $\Gamma_d$
polarization.

Consider an isolated minimal, untilted boundary Dirac crossing
at $(\bm k_*,E_*)$, with linearized Hamiltonian
$h_{\mathrm{edge}}-E_*I=\sum_{a,b}V_{ba}q_a\beta_b$.
Here $\bm q=\bm k-\bm k_*$, $V$ is a real nonsingular velocity
matrix, and the physical Hermitian $2^{n-1}$-dimensional matrices
$\beta_b$ satisfy $\{\beta_a,\beta_b\}=2\delta_{ab}I$.
We retain the entire boundary multiplet; individual energy bands
need not admit a smooth frame at the node.
For the solvable model, assume its Berry connection is flat on
the momentum patch and choose a frame with zero connection,
so projected $X_a$ acts as $i\partial_{k_a}$.
Also assume projected $Y$ acts as $(y_0+\bm c\cdot\bm q)I$,
where $y_0$ is the normal center at the node and $\bm c$ its
momentum gradient.
These position assumptions are additional to spectral isolation.

At $E=E_*$ and $y=y_0$, remove the probe phase
$e^{-i\sum_a r_aq_a}$.
This reduction is related to the oscillator analysis
of linear Weyl localizers \cite{schulz-baldes_spectral_2023}
and the momentum-space Jackiw--Rebbi treatment of boundary
localizers \cite{franca_topological_2024}.
Define
\begin{equation}
\begin{aligned}
A_a&=\sum_bV_{ba}\beta_b\otimes\Gamma_0
 +\kappa c_a I\otimes\Gamma_d,
\end{aligned}
\label{eq:even_d_metric}
\end{equation}
and $
G=V^TV+\kappa^2\bm c\bm c^T,
\  O^TGO=\operatorname{diag}(\alpha_j^2)$
where $O$ is orthogonal and $\alpha_j>0$.
Since $\{A_a,A_b\}=2G_{ab}I$, diagonalizing $G$ identifies
the principal directions of localization.
With $\bm Q=O^T\bm q$, introduce
$\eta_j=\sum_aO_{aj}I\otimes\Gamma_a$,
$\xi_j=\alpha_j^{-1}\sum_aO_{aj}A_a$, and
$\zeta_j=i\eta_j\xi_j$.
The linearized projected localizer becomes $
L_{\mathrm{lin}}=\sum_{j=1}^{p}
\left(\kappa i\partial_{Q_j}\eta_j+\alpha_jQ_j\xi_j\right)$ with
\begin{equation}
\begin{aligned}
L_{\mathrm{lin}}^2=\sum_{j=1}^{p}
\left(-\kappa^2\partial_{Q_j}^2+\alpha_j^2Q_j^2
+\kappa\alpha_j\zeta_j\right).
\end{aligned}
\label{eq:even_d_normal_form}
\end{equation}
Each summand is a momentum-space Jackiw--Rebbi operator
with linear mass $\alpha_jQ_j$.
We construct a zero mode in their common normalizable kernel:
the first-order equations
$\kappa\partial_{Q_j}\bm f=\alpha_jQ_j\zeta_j\bm f$
select $\zeta_j=-1$ in every direction.
The Clifford relations give $\zeta_j^2=I$ and
$[\zeta_i,\zeta_j]=0$, so these conditions can hold simultaneously.
The squared operator then shows that only this common
oscillator ground state has zero eigenvalue.
Their joint projector $\prod_j\frac{I-\zeta_j}{2}$ has rank one on the
$2^p$-dimensional product of the boundary-orbital and Clifford-spinor spaces.
It therefore selects a unique normalized joint spinor $\chi_0$
and the Gaussian zero mode
$
\bm f_0(\bm Q)
=\prod_{j=1}^{p}\left(\frac{\alpha_j}{\pi\kappa}\right)^{1/4}
\exp\!\left[-\frac{1}{2\kappa}\sum_j\alpha_jQ_j^2\right]\chi_0$
with $\zeta_j\chi_0=-\chi_0,\ \chi_0^\dagger\chi_0=1$. 
The envelope factorizes over the principal directions, while
$\chi_0$ need not factorize between physical and Clifford-spinor spaces.
{Restoring the normal term, the zero-mode eigenvalue moves to first order as
$\lambda_0^{\mathrm{lin}}(y)=-\kappa\langle I\otimes\Gamma_d\rangle_{\chi_0}(y-y_0)$.
For $\bm c=0$, $\chi_0$ is an eigenvector of $I\otimes\Gamma_d$ with
eigenvalue $\varepsilon=\pm1$, where $\varepsilon$ is fixed by the
product of $\operatorname{sgn}\det V$, the orientation of the boundary
matrices $\beta_b$, and the orientation of the Clifford generators
$\Gamma_\mu$; that is, by the chirality of the boundary cone once the
orientation of the Clifford generators is chosen.
For $d=2$ this reduces to $\varepsilon=-\operatorname{sgn}(v)$ and
Eq.~\eqref{eq:edge_chirality_slope}.}
For conjugate envelope coordinates $R_j$, the widths and squared
spectrum are
$\Delta Q_j=\sqrt{\frac{\kappa}{2\alpha_j}},
\ \Delta R_j=\sqrt{\frac{\alpha_j}{2\kappa}},
$ and $
\lambda^2=2\kappa\sum_j\alpha_j(m_j+s_j)$ 
where $m_j=0,1,\ldots$ and $s_j=0,1$ are oscillator occupations
and eigenvalues of $(I+\zeta_j)/2$, respectively.
Thus the envelope saturates $\Delta Q_j\Delta R_j=1/2$ in
every principal direction.
Although the internal space grows with dimension, one minimal
crossing still yields one zero mode, with first excited levels
$\pm\sqrt{2\kappa\min_j\alpha_j}$.
In particular, a minimal three-dimensional boundary Weyl cone
of a four-dimensional insulator selects one wavepacket localized
along all three boundary directions.
This coherent-state construction is exact for the
linearized projected model; curvature, nonflat Berry connections,
and coupling to states outside the boundary multiplet require additional terms.

\clearpage

\section*{SUPPLEMENTARY MATERIAL}
\setcounter{figure}{0}
\renewcommand{\thefigure}{S\arabic{figure}}
\renewcommand{\theHfigure}{S\arabic{figure}}
\setcounter{table}{0}
\renewcommand{\thetable}{S\arabic{table}}
\renewcommand{\theHtable}{S\arabic{table}}

\section{Fixed-momentum perturbation theory and validity of the edge-branch reduction}
\label{app:reduction}

At $\kappa=0$, the localizer represents the physical branch
in the direct and inverted copies, with dispersions
$\pm[E_{\mathrm{edge}}(k)-E]$.
Both vanish at $k_*$ and have opposite slopes.
First fix $k=k_*$ and omit the tangential term
$\kappa(X-x)\sigma_x$.
Assuming $u_{k_*}$ is spectrally isolated from other physical states,
$[H(k_*)-E]\sigma_z$ has the two-dimensional zero eigenspace
$u_{k_*}\otimes\mathbb C^2$.
First-order degenerate perturbation theory requires only
diagonalizing the normal position term within this subspace:
$M_\perp^{(1)}(y)
=\kappa\langle u_{k_*}|Y-y|u_{k_*}\rangle\sigma_y
=\kappa[\bar y(k_*)-y]\sigma_y$.
The eigenvalue corrections vanish at $y=\bar y(k_*)$,
identifying $y_0=\bar y(k_*)$
and giving $\lambda_\pm^{(1)}(y)=\pm\kappa(y_0-y)$.
At $y=y_0$, both Clifford-spinor components remain degenerate to
first order, so this step selects no spinor.
Momentum mixing and coupling to states outside the edge branch can contribute
to the $O(\kappa)$ root displacement discussed in End Matter~\ref{app:crossing}.

The tangential term couples nearby momenta and the two copies.
Because the edge continuum is gapless, with arbitrarily close energies,
the fixed-$k$ zero eigenspace cannot describe tangential localization.
We instead retain the smooth edge-state manifold over an isolated
interval $\mathcal I_{\mathrm{edge}}$, using an effective-Hamiltonian
reduction akin to degenerate perturbation theory.
The retained states form a dispersive, gapless continuum
rather than a set of exactly degenerate states.
Within it, we retain finite-$\kappa$ momentum mixing and solve
the effective problem without a further perturbative expansion
about a single-momentum state.

Application to a physical lattice requires the momentum
packet to remain concentrated within an isolated,
approximately linear window, including after its center shifts,
its spatial envelope to fit along the edge, and coupling
to states outside the edge branch to remain small.
The resulting conditions on $\kappa$ stated in Appendix~\ref{app:kappa} concern the
neighborhood of the crossing.
Farther into the bulk, the tracked state may mix with bulk
states and lose its edge character, but $C_L$ remains
constant on every probe interval where the full localizer
is invertible.
The boundary theory therefore explains the index change
without requiring its wavefunction approximation to remain
valid throughout the bulk.
Identifying the endpoint indices with bulk Chern numbers
additionally requires the established gap and finite-size
conditions for the full localizer
\cite{loring_finite_2017,cerjan_classifying_2024,
cerjan_detecting_2025}.

\section{Complete spectrum of the linearized boundary localizer}
\label{app:eigensystem}

For the single boundary branch of the main text, choose
$\chi_+=\xi\chi_-$ and normalized oscillator functions
\[
\varphi_n(q)=
\frac{H_n\!\left(\sqrt{\alpha/\kappa}\,q\right)}
{\sqrt{2^n n!}}\,g_\kappa(q),
\]
where $H_n$ are the physicists' Hermite polynomials.
Together with $g_\kappa\chi_-$, the states
\begin{equation}
\begin{aligned}
\boldsymbol f_{n,\pm}(q)
&=\frac{\varphi_n(q)\chi_-
\pm\varphi_{n-1}(q)\chi_+}{\sqrt2},\\
\lambda_{n,\pm}^{\mathrm{lin}}(y_0)
&=\pm\sqrt{2n\kappa\alpha},
\qquad n\geq1,
\end{aligned}
\label{eq:em2_full_boundary_spectrum}
\end{equation}
form the complete linear-continuum eigensystem.

Using
$\sigma_y=(\kappa c/\alpha)\xi+(v/\alpha)\zeta$,
we rewrite Eq.~\eqref{eq:momentum_JR} as
\begin{equation}
\begin{aligned}
L_{\mathrm{edge}}^{\mathrm{lin}}(y)
={}&i\kappa\eta\partial_q+\alpha q\xi\\
&-\kappa(y-y_0)
\left(\frac{\kappa c}{\alpha}\xi
+\frac{v}{\alpha}\zeta\right).
\end{aligned}
\label{eq:rotated_boundary_localizer}
\end{equation}

Moving the probe by $\delta y=y-y_0$ adds the perturbation
$\delta L=-\kappa\delta y\,\sigma_y$.
First-order perturbation theory evaluates its expectation
in the normalized zero mode $\boldsymbol f_0=g_\kappa\chi_-$
of Eq.~\eqref{eq:boundary_zero_mode}.
Since $\chi_-^\dagger\sigma_y\chi_-=-v/\alpha$,
the eigenvalue shift is $\kappa v\delta y/\alpha$.
The shifted operator is
\begin{equation}
\begin{aligned}
L_{\mathrm{edge}}^{\mathrm{lin}}(y)
&=i\kappa\eta\partial_q+\alpha(q-q_y)\xi
-\varepsilon_y\zeta,\\
q_y&=\frac{\kappa^2c}{\alpha^2}\delta y,
\qquad
\varepsilon_y=\frac{\kappa v}{\alpha}\delta y.
\end{aligned}
\label{eq:displaced_boundary_localizer}
\end{equation}
Its first two terms annihilate
$g_\kappa(q-q_y)\chi_-$ and anticommute with $\zeta$,
giving
\begin{equation}
\begin{aligned}
\lambda_0^{\mathrm{lin}}(y)&=\varepsilon_y,\\
\lambda_{n,\pm}^{\mathrm{lin}}(y)
&=\pm\sqrt{2n\kappa\alpha+\varepsilon_y^2}.
\end{aligned}
\label{eq:em2_displaced_spectrum}
\end{equation}
For $c=0$ the envelope is unchanged by $y$;
for $c\ne0$ its momentum center also moves.
The subscript $0$ tracks this branch;
it is a zero mode only at $y=y_0$.
Thus the packet retains its spinor and width,
its center shifts by $q_y$, and the excited pairs remain
nonzero.
Physical momentum amplitudes restore the phase
$\boldsymbol F=e^{-ixq}\boldsymbol f$.

\section{Clifford algebra orientation and sign choice}
\label{app:clifford}
\begin{figure}[!h]
    \centering
    \includegraphics[width=\columnwidth]{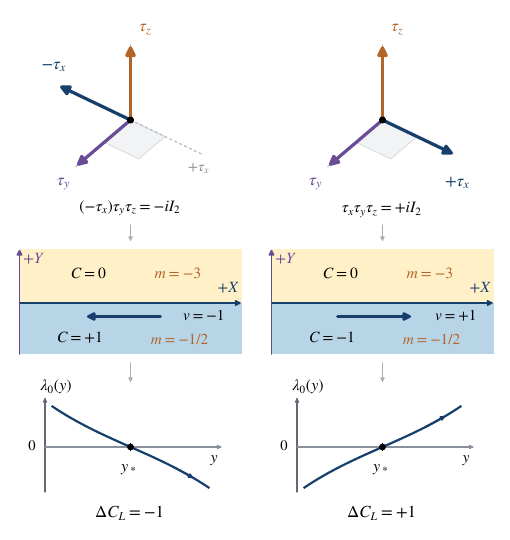}
    \caption{%
    Localizer readout of edge chirality for two QWZ Hamiltonians
    with the same mass interface and fixed real-space axes.
    The left column uses Eq.~\eqref{eq:QWZ_Hamiltonian};
    the right reverses only the tangential kinetic term,
    $-\sin k_x\tau_x\to+\sin k_x\tau_x$.
    The upper triads show the opposite orientation of the
    ordered triad of physical matrices multiplying the tangential, normal, and mass terms;
    this orientation of the physical Hamiltonian is distinct from the orientation of the
    Clifford generators in Eq.~\eqref{eq:L2d}, which is held fixed.
    At $E=0$ and $k_*=0$, the edge velocities are
    $v=-1$ and $+1$, respectively.
    For an isolated boundary crossing at small positive $\kappa$,
    increasing $y$ gives downward and upward crossings with
    $\Delta C_L=-1$ and $+1$, respectively, using the convention
    of Eq.~\eqref{eq:L2d}, consistent with
    Table~\ref{tab:chirality_readout}.
    Curves are schematic; $y_*$ marks the full-localizer root.
    }
    \label{fig:pauli_handedness}
\end{figure}

{The sign of
the chirality  depends on the Clifford algebra orientation, which involves a sign choice.
The three Clifford generators in Eq.~\eqref{eq:L2d} satisfy
$\sigma_z\sigma_x\sigma_y=+i$.
The other, inequivalent choice, $\sigma_z\sigma_x\sigma_y=-i$, is
obtained by $\sigma_y\to-\sigma_y$ and reverses the sign of $C_L$;
this is the known sign ambiguity in the construction of the localizer.
In the boundary theory the orientation enters in a simple manner.
The matrix $\zeta\equiv i\eta\xi$,
Eq.~\eqref{eq:edge_localizer_squared} with its $+\kappa\alpha\zeta$
term, and the Jackiw--Rebbi equation
$\kappa\partial_q\boldsymbol f=\alpha q\zeta\boldsymbol f$ are all
unchanged, so normalizability still selects $\zeta=-1$ for $\kappa>0$.
What changes is the sign of the generator multiplying the normal
coordinate relative to $\zeta$.
The polarization of the zero mode along that generator,
the slope in Eq.~\eqref{eq:edge_chirality_slope}, and $\Delta C_L$
therefore all reverse.
For a fixed physical Hamiltonian, this change of convention
does not reverse the physical propagation direction.
A second, independent orientation belongs to the physical Hamiltonian:
reversing its tangential kinetic term at fixed Clifford generators
reverses $v$ (Fig.~\ref{fig:pauli_handedness}).
The sign of $\Delta C_L$ is the product of the two
(Table~\ref{tab:chirality_readout}): once the orientation of the
Clifford generators is fixed, the change $\Delta C_L$ of the localizer
index is determined by the chirality of the edge state alone.
Table~\ref{tab:chirality_readout} lists the readout for the two signs of
$v$; for the opposite Clifford orientation, $\sigma_y\to-\sigma_y$, its
last two columns change sign.
}

\begin{table}[t]
\centering
\caption{%
Chirality readout for increasing $y$, using the conventions
of Eq.~\eqref{eq:L2d}.
The polarization is evaluated in $\chi_-$, and the slope
follows from the linear boundary theory.
Here $\Delta C_L=C_L(y_*+0)-C_L(y_*-0)$ denotes the
corresponding jump across an isolated full-localizer
crossing.
Figure~\ref{fig:geometry_mechanism} illustrates
the left-moving case corresponding to the second row.%
}
\label{tab:chirality_readout}
\small
\setlength{\tabcolsep}{3pt}
\renewcommand{\arraystretch}{1.2}
\begin{tabular*}{\columnwidth}
{@{\extracolsep{\fill}}cccc@{}}
\toprule
$E_{\mathrm{edge}}(q)-E$
& $\operatorname{sgn}\langle\sigma_y\rangle$
& $\operatorname{sgn}(\partial_y\lambda_0^{\mathrm{lin}})$
& $\Delta C_L$ \\
\midrule
$+|v|q$ & $-$ & $+$ & $+1$ \\
$-|v|q$ & $+$ & $-$ & $-1$ \\
\bottomrule
\end{tabular*}
\end{table}

\begin{figure}[t]
    \centering
    \includegraphics[width=\columnwidth]{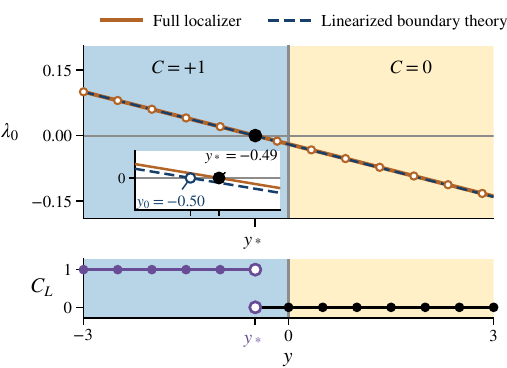}
    \caption{
    Full-localizer eigenvalue $\lambda_0(y)$ of
    Fig.~\ref{fig:geometry_mechanism}(c) (orange curve and open circles)
    over a wider range of $y$, together with a comparison with the leading-order
    (linearized) term
    $\lambda_0^{\mathrm{lin}}(y)=\kappa v(y-y_0)/\alpha$ (blue dashed
    line), which crosses zero at $y_0$.
    The edge-projected boundary localizer,
    Eq.~\eqref{eq:boundary_localizer} before linearization, contains
    the $O(\kappa)$ shift $\kappa\beta_{\mathrm{edge}}=\kappa/3$ that
    moves its crossing from $y_0$ to $y_P$; here the mixed-metric
    correction vanishes, so $y_*=y_P+o(\kappa)$
    (End Matter~\ref{app:crossing}).
    The dashed line does not include this shift.
    Inset: the full root $y_*$ (black dot) and the leading-order root
    $y_0$ (open circle), with labels rounded to two digits.
    {Note that the leading-order boundary-projected prediction $y_0+\kappa/3=-0.487$ [Eq.~\eqref{eq:QWZ_projected_crossing}] agrees with the full localizer computation $y_*$ to the quoted precision.}
    Lower plot: $C_L$ as in Fig.~\ref{fig:geometry_mechanism}(c).
    }
    \label{fig:geometry_appendix}
\end{figure}

\section{Range of $\kappa$}
\label{app:kappa}

{Application to a physical lattice requires $\kappa$ in the window
$|v|/L_\parallel^2\ll\kappa\ll\Delta_E^2/|v|$,
where $L_\parallel$ is the length of the edge and $\Delta_E$ is the
distance from $E$ to the nearest end of the isolated, approximately
linear energy window of the edge branch:
the packet length $\sqrt{|v|/2\kappa}$ must fit along the edge, and
the packet energy width $\sqrt{\kappa|v|/2}$ and the first excited
level $\sqrt{2\kappa|v|}$ must stay inside that window.}

\begin{figure}[t]
    \centering
    \includegraphics[width=\columnwidth]{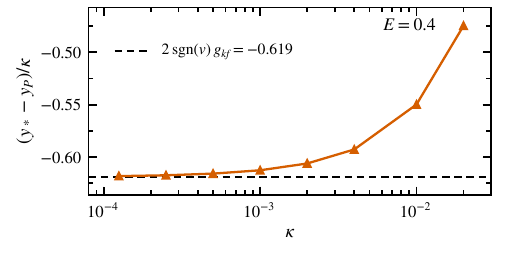}
    \caption{
    Normalized difference $(y_*-y_P)/\kappa$ between independently
    computed full and edge-projected zero crossings at $E=0.4$.
    Triangles show numerical data, with connecting lines as guides
    to the eye.
    The dashed line gives the independently calculated small-$\kappa$
    prediction $2\operatorname{sgn}(v)g_{kf}\simeq-0.619$.
    Boundary conditions, masses, and conventions are as for Fig.~\ref{fig:crossing}.
    The calculation uses $N_y=64$ and $N_x=96$--$1088$, increasing the
    tangential size as $\kappa$ decreases to contain the wavepacket.
    }
    \label{fig:mixed_metric_appendix}
\end{figure}

\section{Numerically computed boundary-projected zero crossing $y_P$ to numerically verify mixed quantum metric extraction}
\label{app:numericsyP}

For Fig.~\ref{fig:mixed_metric_appendix}, we truncate the interface profiles
in Eq.~\eqref{eq:QWZ_edge_data} to the $N_y$ physical layers and
renormalize each profile, denoting the result by $\tilde u_k$.
On the grid $k_j=2\pi j/N_x$ in the first Brillouin zone, we retain
$|k_j-k_*|<0.78$ and form the orthonormal columns
\[
B_j(X,Y)=\frac{e^{ik_jX}}{\sqrt{N_x}}\tilde u_{k_j}(Y).
\]
With $\widehat B=B\otimes I_2$, the projected localizer is
\[
L_P(y)=\widehat B^\dagger L_\kappa(E,0,y)\widehat B,
\]
using the same finite Hamiltonian and position matrices as the full
calculation, including the absence of hoppings connecting opposite
ends of the open rectangle.
The Fourier grid specifies the projection basis and does not impose
periodic physical boundary conditions.
We determine $y_P$ by inverse iteration of
\[
L_P(y_0)z=\kappa(y_P-y_0)\sigma_y z,
\]
seeded by the Gaussian interface packet, and check the residual in
$L_P(y_P)$.
The projected root is independently verified by Hermitian
eigensolves with Newton refinement; the full root $y_*$ is computed
separately, without using $y_P$ or the mixed-metric prediction.
Increasing the momentum half-window from $0.78$ to $1.06$ changes
$y_P$ by less than $6.1\times10^{-8}$ over the tested data.

\section{Four-dimensional topological phases explicit example}
\label{app:4d}

\emph{4D lattice model.---}
We realize the boundary Weyl cone in a lattice model and calculate its projected localizer.
Set the lattice spacing and hopping energy to unity.
In the physical orbital space
$\mathbb C_\tau^2\otimes\mathbb C_\beta^2$, choose
\begin{equation}
\begin{aligned}
\gamma_0&=\tau_z\otimes I_2,
\qquad \gamma_4=\tau_y\otimes I_2,\\
\gamma_a&=\tau_x\otimes\beta_a,
\qquad a=1,2,3.
\end{aligned}
\label{eq:em4_physical_matrices}
\end{equation}
These satisfy the Clifford relations, with
$\gamma_0\gamma_1\gamma_2\gamma_3\gamma_4=-I_4$.
For tangential momentum $\bm k=(k_1,k_2,k_3)$ and
normal momentum $k_\perp$, take
\begin{equation}
\begin{aligned}
h_4(\bm k,k_\perp)
={}&\sum_{a=1}^3\sin k_a\,\gamma_a
+\sin k_\perp\,\gamma_4\\
&+\left(m+\sum_{a=1}^3\cos k_a+\cos k_\perp\right)\gamma_0.
\end{aligned}
\label{eq:em4_lattice_model}
\end{equation}
At half filling, the bulk is gapped with second Chern number $C_2$ satisfying $|C_2|=1$
for $-4<m<-2$ \cite{qi_topological_2008}.

\emph{Boundary Weyl states.---}
Open the normal direction into layers $j=0,1,\ldots$,
with $Y|j\rangle=j|j\rangle$, and retain periodic
tangential directions.
The hopping from $j$ to $j+1$ is
$T=(\gamma_0+i\gamma_4)/2$.
For $\chi_B=(1,-1)^T/\sqrt2$ and
$\varphi\in\mathbb C_\beta^2$,
$T(\chi_B\otimes\varphi)=0$ and
$T^\dagger(\chi_B\otimes\varphi)
=\gamma_0(\chi_B\otimes\varphi)$.
The layer equations give
\begin{equation}
\begin{aligned}
|u_{\bm k}\rangle
&=\sqrt{1-r_4(\bm k)^2}
\sum_{j\geq0}r_4(\bm k)^j|j\rangle\otimes\chi_B,\\
r_4(\bm k)&=-\left(m+\sum_{a=1}^3\cos k_a\right),
\qquad |r_4(\bm k)|<1.
\end{aligned}
\label{eq:em4_boundary_profile}
\end{equation}

This selection of the decaying solution parallels the Jackiw--Rebbi
construction \cite{jackiw_solitons_1976}.
For $D=-iB\partial_s+m(s)M$, with Hermitian
$B^2=M^2=I$ and $\{B,M\}=0$, the grading $S=iBM$
gives $\partial_su=-m(s)Su$;
normalizability selects the decaying sector of a
sign-changing mass wall.
The partner operators
$D^2=-\partial_s^2+m(s)^2-m'(s)S$
determine the nonzero eigensystem and become harmonic
oscillators for a linear mass.

Compression in
$|\bm k\rangle\otimes|u_{\bm k}\rangle\otimes\varphi$
gives
\begin{equation}
\begin{aligned}
h_{\mathrm{edge}}(\bm k)
&=-\sum_{a=1}^3\sin k_a\,\beta_a,\\
Y_{\mathrm{edge}}(\bm k)
&=\bar y(\bm k)I_2,
\qquad
\bar y(\bm k)=\frac{r_4(\bm k)^2}{1-r_4(\bm k)^2}.
\end{aligned}
\label{eq:em4_boundary_operators}
\end{equation}
The energies are $\pm\sqrt{\sum_a\sin^2k_a}$;
only the node $\bm k=\bm0$ is normalizable in this mass range.
On an isolated patch inside $|r_4|<1$, let $P_4$ retain
the full Weyl multiplet and $\widehat P_4=P_4\otimes I_4$.
Since $\langle u_{\bm k}|\partial_{k_a}u_{\bm k}\rangle=0$,
this frame has zero Berry connection and projected $X_a$
acts as $i\partial_{k_a}$.

\emph{4D localizer spectrum.---}
In the Clifford-spinor space
$\mathbb C_\mu^2\otimes\mathbb C_\nu^2$, with independent Pauli matrices $\mu_i$ and $\nu_i$, choose
\begin{equation}
\begin{aligned}
\Gamma_0&=\mu_z\otimes I_2,
\qquad \Gamma_4=\mu_x\otimes I_2,\\
\Gamma_a&=\mu_y\otimes\nu_a.
\end{aligned}
\label{eq:em4_auxiliary_matrices}
\end{equation}
These satisfy the Clifford relations, with
$\Gamma_0\Gamma_1\Gamma_2\Gamma_3\Gamma_4=+I_4$.
Compression gives the eight-component operator
\begin{equation}
\begin{aligned}
L_{\mathrm{edge}}^{(4)}
={}&[h_{\mathrm{edge}}(\bm k)-EI_2]\otimes\Gamma_0\\
&+\kappa\sum_{a=1}^3
(i\partial_{k_a}-r_a)I_2\otimes\Gamma_a\\
&+\kappa[\bar y(\bm k)-y]I_2\otimes\Gamma_4.
\end{aligned}
\label{eq:em4_projected_localizer}
\end{equation}

At $E=0$ and $y=y_0$, set $\bm q=\bm k$,
$r_{4,0}=-(m+3)$, and
$y_0=r_{4,0}^2/(1-r_{4,0}^2)$.
Here $\nabla\bar y(\bm0)=0$ and $V=-I_3$.
Removing $e^{-i\bm r\cdot\bm q}$ and linearizing gives
\begin{equation}
\begin{aligned}
L_{\mathrm{lin}}^{(4)}
={}&-\sum_{a=1}^3q_a\beta_a\otimes\Gamma_0\\
&+\kappa\sum_{a=1}^3
i\partial_{q_a}I_2\otimes\Gamma_a.
\end{aligned}
\label{eq:em4_linear_localizer}
\end{equation}
With $\zeta_a=\beta_a\otimes\mu_x\otimes\nu_a$,
\begin{equation}
\bigl(L_{\mathrm{lin}}^{(4)}\bigr)^2
=\sum_{a=1}^3\left[
-\kappa^2\partial_{q_a}^2+q_a^2+\kappa\zeta_a
\right].
\label{eq:em4_oscillator_square}
\end{equation}
The $\zeta_a$ commute and square to $I_8$.
Their joint projector
$\Pi_0=\prod_{a=1}^3\frac{I_8-\zeta_a}{2}$
has trace one, since every nonempty product of the
$\zeta_a$ is traceless, selecting a unique zero mode.

In product kets ordered as $\beta,\mu,\nu$,
arrows denote $\beta_3,\nu_3$ eigenstates and
$\mu_x|+\rangle=|+\rangle$.
The zero-mode spinor and normalized envelope are
\begin{equation}
\chi_0=\frac{
|\uparrow,+,\downarrow\rangle
-|\downarrow,+,\uparrow\rangle}{\sqrt2},
\label{eq:em4_internal_zero}
\end{equation}
\begin{equation}
\bm F_0(\bm q)
=(\pi\kappa)^{-3/4}
e^{-i\bm r\cdot\bm q}
e^{-|\bm q|^2/(2\kappa)}\chi_0.
\label{eq:em4_gaussian_zero}
\end{equation}
The envelope widths are
$\Delta k_a=\sqrt{\kappa/2}$ and
$\Delta x_a=1/\sqrt{2\kappa}$.
For oscillator occupations $n_a=0,1,\ldots$ and
eigenvalues $s_a=0,1$ of $(I_8+\zeta_a)/2$,
\begin{equation}
\lambda^2=2\kappa\sum_{a=1}^3(n_a+s_a).
\label{eq:em4_spectrum}
\end{equation}
The grading $C_4=I_2\otimes\Gamma_4$ pairs nonzero levels;
the isotropic first excited shell has three states
at each $\lambda=\pm\sqrt{2\kappa}$.
Since $C_4\chi_0=\chi_0$, normal probe motion gives
\begin{equation}
\lambda_0^{(4),\mathrm{lin}}(y)=-\kappa(y-y_0).
\label{eq:em4_normal_crossing}
\end{equation}
Changing $\Gamma_4$ to $-\Gamma_4$ reverses this slope.

\emph{Projected crossing shift.---}
The transverse profile expands as
\begin{equation}
\bar y(\bm q)
=y_0+\frac{r_{4,0}}{(1-r_{4,0}^2)^2}|\bm q|^2
+O(|\bm q|^4).
\label{eq:em4_center_curvature}
\end{equation}
The anticommutator with $C_4$ gives
$y_P=\langle\bar y\rangle$ at a projected zero.
Using $\langle|\bm q|^2\rangle=3\kappa/2$, with
cubic dispersion corrections affecting this moment
only at $O(\kappa^2)$, yields
\begin{equation}
y_P=y_0+\frac{3\kappa r_{4,0}}
{2(1-r_{4,0}^2)^2}+O(\kappa^2).
\label{eq:em4_projected_shift}
\end{equation}
For $m=-5/2$, this gives
$y_0=1/3$ and $y_P=1/3-4\kappa/3+O(\kappa^2)$.

The transverse profile and boundary operators are exact
for the lattice half-space; the Gaussian, spectrum,
and normal continuation are exact for the linearized
projected continuum model.
The small-$\kappa$ displacement assumes fixed mass and
an isolated momentum patch.
A finite-sample construction requires a smooth cutoff and
confinement lengths small compared with the sample dimensions.
Coupling to states outside the boundary multiplet can further shift $y_*$.

\end{document}